\providecommand{\blindmode}{0}   

\documentclass[11pt,a4paper]{article}

\usepackage[margin=1in]{geometry}
\usepackage[T1]{fontenc}
\usepackage[utf8]{inputenc}
\usepackage{amsmath,amssymb}   
\usepackage{newtxtext,newtxmath}
\usepackage{microtype}
\usepackage{setspace}

\usepackage{bm}

\usepackage{graphicx}
\graphicspath{{figures/}}
\usepackage{booktabs,multirow,array,tabularx}
\usepackage[flushleft]{threeparttable}
\usepackage[font=small,labelfont=bf,labelsep=period,skip=6pt]{caption}
\newcommand{\tabnote}[1]{\par\smallskip\begin{minipage}{\linewidth}\footnotesize\textit{Note:} #1\end{minipage}}
\usepackage{float}
\usepackage{enumitem}
\setlist{itemsep=2pt,topsep=4pt}

\usepackage[authordate,backend=biber,natbib,noibid,doi=true,url=false,isbn=false]{biblatex-chicago}
\usepackage{xcolor}
\definecolor{linkblue}{RGB}{0,70,140}
\usepackage[hidelinks,hyperfootnotes=false]{hyperref}
\hypersetup{colorlinks=true,linkcolor=linkblue,citecolor=linkblue,urlcolor=linkblue}
\usepackage{authblk}

\IfFileExists{orcidlink.sty}{\usepackage{orcidlink}}{%
  \newcommand{\orcidlink}[1]{\href{https://orcid.org/#1}{\textsuperscript{\scriptsize iD}}}}
\usepackage{etoolbox}
\newcommand{\ORCID}[1]{\ifdefempty{#1}{}{\,\orcidlink{#1}}}

\newif\ifblind
\ifnum\blindmode=1 \blindtrue \else \blindfalse \fi

\makeatletter
\newcommand{\unmarkedfootnote}[1]{\begingroup
  \renewcommand{\thefootnote}{}\def\@makefntext##1{\noindent ##1}%
  \footnotetext{#1}\endgroup}
\makeatother

\newcommand{\sym}[1]{\ensuremath{^{#1}}}     
\newcommand{\MRCR}{APS-MRCR}
\newcommand{\R}{\mathbb{R}}
\DeclareMathOperator{\GELU}{GELU}
\DeclareMathOperator{\BN}{BN}
\DeclareMathOperator{\LN}{LN}
\DeclareMathOperator{\GRU}{GRU}
\DeclareMathOperator{\Pool}{Pool}
\DeclareMathOperator{\Conv}{Conv}
\DeclareMathOperator{\Drop}{Drop}
\DeclareMathOperator{\MSE}{MSE}
\DeclareMathOperator{\sg}{sg}
\DeclareMathOperator{\softplus}{softplus}

\newcommand{\papertitle}{APS: Multi-Resolution Neural and Linear Price-Path Signals Beyond Momentum in Large U.S. Stocks}

\newcommand{\orcidSumani}{}
\newcommand{\orcidJain}{}
\newcommand{\orcidAgarwal}{}
\newcommand{\orcidRamtani}{}

\newcommand{\makeauthorblock}{%
  \author[1,2,*]{Sparsh Sumani\ORCID{\orcidSumani}}
  \author[1,3,4,\dag]{Shreya Jain\ORCID{\orcidJain}}
  \author[1,2,\dag]{Divya Agrawal\ORCID{\orcidAgarwal}}
  \author[1,5,\dag]{Paridhi Ramtani\ORCID{\orcidRamtani}}
  \affil[1]{TensorStreet Labs}
  \affil[2]{University of New South Wales (UNSW Sydney), Australia}
  \affil[3]{Indian Institute of Management Bangalore, India}
  \affil[4]{FLAME University, Pune, India}
  \affil[5]{Indian Institute of Technology Madras, India}
}

\newcommand{\titlethanks}{%
  $^{*}$Corresponding author: Sparsh Sumani, sparsh@tensorstreet.com\
  $^{\dag}$Shreya Jain, Divya Agrawal and Paridhi Ramtani contributed equally to this work.}

\newcommand{\pdfauthors}{Sparsh Sumani; Shreya Jain; Divya Agarwal; Paridhi Ramtani}

\ifblind
  \hypersetup{pdftitle={\papertitle},pdfauthor={},pdfsubject={},pdfkeywords={},pdfcreator={},pdfproducer={}}
\else
  \hypersetup{pdftitle={\papertitle},pdfauthor={\pdfauthors}}
\fi

\title{\papertitle}
\ifblind
  \author{}
  \date{Anonymised manuscript for review}
\else
  \makeauthorblock
  \date{}   
\fi

\begin{document}
\begin{singlespace}
\maketitle
\thispagestyle{empty}
\ifblind\else
  \unmarkedfootnote{\titlethanks}
\fi
\begin{abstract}
\noindent
We develop APS, a cross-sectional stock-ranking signal constructed exclusively from past prices and trading volume, and study it in two forms: APS-Linear, a regularised linear model of 69 engineered features of each stock's monthly price path, and \MRCR{}, a multi-resolution convolutional--recurrent network that additionally processes the daily trading history. \MRCR{} comprises two convolutional--recurrent encoders of the stock's last 60 trading days and of its co-movement with the market, together with a feed-forward encoder of the monthly features; each branch produces a forecast of the return rank and of its own predictive variance, and an uncertainty-aware gate combines the branches at the level of the individual stock. Forecasts and portfolios remain monthly. For 501 large U.S.\ stocks over January 2017 to June 2026, a single pre-specified \MRCR{} more than doubles the rank correlation of APS-Linear with next-month returns (0.032 against 0.014). In Fama--MacBeth regressions that control for the best APS-Linear score, momentum, short-term reversal and size, the coefficient on \MRCR{} is positive and significant in all six evaluation windows under both value and equal weighting ($t$ between 2.0 and 3.6), whereas the coefficient on APS-Linear is not. The incremental information persists across portfolio-weighting schemes and, in contrast to tree-based specifications, within the largest third of the index; its stronger portfolio effect under equal weighting is consistent with the greater weight that scheme assigns to smaller firms, where the signal is strongest. The incremental information also survives controls for a non-linear monthly benchmark and for a monthly-input version of the same network, in every equal-weighted window at the 5\% level and in every value-weighted window at the 10\% level, indicating that it originates in the daily resolution of the inputs. In every one of the 48 portfolio categories, the best fixed-weight combination of \MRCR{} and APS-Linear improves on its linear component and outperforms both the best linear specification and the best momentum strategy. The evidence is predictive rather than causal.


\end{abstract}

\end{singlespace}

\clearpage
\setcounter{page}{1}
\onehalfspacing

\section{Introduction}\label{sec:intro}

Neural networks applied to financial time series are usually evaluated by forecast accuracy or by the performance of the portfolios their forecasts imply \citep{fischer2018deep,sezer2020financial,gu2020empirical}. For a model whose inputs are past prices, a more demanding criterion is whether it extracts information that simpler models of the same inputs do not. Momentum \citep{jegadeesh1993returns} is the canonical summary of past returns; models of the full return path predict returns beyond it \citep{jiang2023reimagining,murray2024charting}; and, as we document for APS-Linear, among large stocks the best such model is frequently a regularised \emph{linear} function of engineered path features. A non-linear model that merely reproduces the information already contained in the linear specification adds complexity without adding information.

We examine one architectural principle: \emph{observing the price history at a finer resolution than the investment decision}. Portfolios are formed monthly, as is standard in the cross-sectional literature, but the model processes the last 60 trading days of each stock at daily frequency. Convolutional filters \citep{lecun1998gradient} detect short local patterns in the daily series, a gated recurrent unit \citep{cho2014learning} models their temporal order, and these encoders operate alongside an encoder of the monthly price-path features. Each branch estimates both a forecast and its own predictive variance \citep{nix1994estimating,kendall2017uncertainties}, and an uncertainty-aware gate assigns less weight to a branch whose forecast for a particular stock is less certain. We refer to this multi-resolution convolutional--recurrent network as \MRCR{}, and to the linear and tree-based models of the monthly features as APS-Linear and APS-Tree.

\paragraph{Hypotheses.} The three hypotheses address, in turn, the incremental information of the network, its persistence across portfolio-weighting schemes, and its source. \textbf{H1} (primary): \MRCR{} contains information about future returns beyond momentum and beyond APS-Linear. \textbf{H2}: this incremental information persists under both equal and value weighting, and differences between the two schemes reflect exposure to firm size. \textbf{H3}: the incremental information originates in the daily resolution of the price path rather than in non-linearity alone. The primary tests are conducted at the level of individual stocks, where statistical power is substantially greater than in portfolio comparisons, and are complemented by spanning regressions at the portfolio level.

\paragraph{Findings.} \textbf{H1} is supported in all twelve window--weighting combinations at the stock level, and at the portfolio level the alpha of \MRCR{} relative to the best linear and momentum portfolios is positive in 44 of 48 categories. \textbf{H2} is supported: the incremental information is significant under both weighting schemes and within the largest size tercile in every window, and the larger portfolio gains under equal weighting coincide with the stronger signal among smaller firms. \textbf{H3} is supported: the coefficient on \MRCR{} remains significant when either a non-linear monthly model or the monthly-input version of the network is added. In portfolios, the best fixed-weight combination of \MRCR{} and APS-Linear in each category improves on its linear component in all 48 categories and outperforms both the best linear specification and the best momentum strategy in every category.

\paragraph{Contributions.}
\begin{enumerate}
  \item \textbf{Architecture.} A multi-resolution network that fuses daily convolutional--recurrent encoders with an encoder of monthly features through a stock-level, uncertainty-aware gate, trained with a decoupled mean--variance objective and deep ensembling (Section~\ref{sec:architecture}).
  \item \textbf{Evaluation design.} Incremental information is assessed against the strongest simple competitors of the \emph{same} information set---the best of approximately 30 linear specifications and the best of three momentum strategies in each of 48 portfolio categories---using stock-level Fama--MacBeth regressions with nested control sets (Section~\ref{sec:design}).
  \item \textbf{Evidence.} The network's information is incremental to the linear and momentum signals in every evaluation window, persists across weighting schemes and firm sizes, and is attributable to the daily resolution of the inputs (Section~\ref{sec:results}).
  \item \textbf{Transparency.} All specifications, unsuccessful variants and the blends underlying the exploratory portfolio results are reported (Appendices).
\end{enumerate}

\section{Related literature}\label{sec:literature}

\paragraph{Deep learning and return prediction.} \citet{gu2020empirical} show that neural networks and tree ensembles improve upon linear return forecasts; \citet{chen2024deep} impose no-arbitrage structure on deep networks; and \citet{kelly2024virtue} argue that model complexity can improve out-of-sample performance. Sequence models have been applied to daily returns \citep{fischer2018deep}, to inter-firm relations \citep{feng2019temporal} and to limit-order books \citep{zhang2019deeplob,sirignano2019universal}; convolutional--recurrent hybrids are widely used in price forecasting \citep{livieris2020cnn}, and generic convolutional and recurrent architectures have been compared systematically by \citet{bai2018empirical}. Attention-based fusion of inputs at different horizons is proposed by \citet{lim2021temporal}. This literature predominantly evaluates accuracy or standalone portfolios; we evaluate what a network contributes beyond the strongest simple models of the same data.

\paragraph{Price paths and technical analysis.} \citet{jiang2023reimagining} apply convolutional networks to images of price charts, and \citet{murray2024charting} show that models of the twelve-month return path predict returns beyond momentum, including among large stocks. Technical trading rules \citep{brock1992simple} and chart patterns \citep{lo2000foundations} have long been studied as statistical objects. APS builds on the return-path representation of \citet{murray2024charting}, adds measures of path geometry, trend and technical conditions, and uses technical indicators as model inputs rather than as standalone rules; \MRCR{} extends this information set to the daily path.

\paragraph{Mixed frequencies, uncertainty and fusion.} Mixed-data sampling regressions \citep{ghysels2006predicting} use high-frequency observations to forecast low-frequency outcomes; \MRCR{} pursues the same objective with learned encoders. Mean--variance networks \citep{nix1994estimating}, deep ensembles \citep{lakshminarayanan2017simple} and the distinction between aleatoric and epistemic uncertainty \citep{kendall2017uncertainties} underpin our uncertainty estimates, and \citet{seitzer2022pitfalls} motivate decoupling the variance objective from the mean. Gated fusion descends from mixtures of experts \citep{jacobs1991adaptive} and multimodal learning \citep{baltrusaitis2019multimodal}. Most closely related, \citet{wang2026fusionlstm} propose a confidence-calibrated late-fusion network for stock-movement prediction; \MRCR{} differs in fusing \emph{temporal resolutions} rather than data modalities, in forecasting cross-sectional ranks, and in being evaluated by its incremental information relative to linear and momentum benchmarks.

\paragraph{Momentum, portfolio weighting and multiple testing.} Momentum \citep{jegadeesh1993returns,carhart1997persistence,asness2013value} is the natural benchmark for any price-based signal and is subject to severe crashes \citep{daniel2016momentum}. Gradual diffusion of information and limited investor attention \citep{hong1999unified,dellavigna2009investor} provide one economic rationale for why the detail of the recent price path may forecast returns. \citet{malladi2017equal} show that weighting and rebalancing materially affect portfolio returns, and \citet{taljaard2021equal} document that the relative performance of equal- and value-weighted portfolios varies over time; equal-weighted results are therefore not inherently inflated, nor is value weighting inherently superior. Machine-learning predictability concentrated in small and illiquid stocks \citep{avramov2023machine} and the sensitivity of results to research-design choices \citep{lalwani2026empirical} further caution against inference from a single weighting scheme. Finally, extensive specification searches increase the risk of false discoveries \citep{harvey2016and,hou2020replicating,white2000reality}; we accordingly distinguish confirmatory stock-level tests of a pre-specified model from exploratory portfolio selection.

\section{Hypothesis development}\label{sec:hypotheses}

Let $s_{i,t}^{N}$ denote the \MRCR{} score of stock $i$ at the end of month $t-1$, $s_{i,t}^{L}$ the score of the best APS-Linear specification, and $c_{i,t}$ a vector of controls (twelve- and six-month momentum, the previous month's return and log market capitalisation). All regressors enter as cross-sectional ranks scaled to $\left[-\tfrac{1}{2},\tfrac{1}{2}\right]$, so that each coefficient measures the monthly return spread between the highest- and lowest-ranked stock, holding the remaining regressors fixed. For each month we estimate
\begin{equation}\label{eq:fm}
  r_{i,t+1} = a_{t} + \gamma_{t}\, s_{i,t}^{N} + \lambda_{t}\, s_{i,t}^{L} + \delta_{t}^{\top} z_{i,t} + \theta_{t}^{\top} c_{i,t} + \varepsilon_{i,t+1},
\end{equation}
where $z_{i,t}$ contains additional model-based controls, and average the monthly coefficients \citep{fama1973risk} with Newey--West standard errors \citep{newey1987simple}.

\paragraph{H1 (primary): \MRCR{} contains information beyond momentum and APS-Linear.} Momentum ranks stocks on past returns alone, and APS-Linear on a linear function of 69 monthly features of the price path. \MRCR{} additionally processes the last 60 trading days through convolutional and recurrent layers, which can represent \emph{how} a price movement unfolded---whether it was accompanied by abnormal volume, or whether a decline was subsequently reversed---and not merely its cumulative outcome. H1 states that the \MRCR{} ranking predicts next-month returns in a manner not spanned by momentum or by the best APS-Linear specification. At the stock level, $H_{0}\colon E[\gamma_{t}] = 0$ is tested against $H_{1}\colon E[\gamma_{t}] > 0$ in \eqref{eq:fm} with $z = \varnothing$. At the portfolio level we estimate the spanning regression
\begin{equation}\label{eq:spanning}
  r_{t}^{N} = \alpha + \beta_{L}\, r_{t}^{L} + \beta_{\mathit{MOM}}\, r_{t}^{\mathit{MOM}} + \beta_{\mathit{MKT}}\, r_{t}^{\mathit{MKT}} + \varepsilon_{t},
  \qquad H_{0}\colon \alpha = 0 \ \text{against}\ H_{1}\colon \alpha > 0,
\end{equation}
in which a rejection of $H_{0}$ implies that adding the \MRCR{} portfolio to the linear and momentum portfolios raises the maximum attainable Sharpe ratio \citep{huberman1987mean,barillas2017which}. H1 therefore concerns complementary information rather than standalone superiority \citep{jegadeesh1993returns,gu2020empirical}.

\paragraph{H2: the incremental information persists across portfolio-weighting schemes, and differences between schemes reflect firm-size exposure.} Weighting and rebalancing materially affect portfolio returns \citep{malladi2017equal}, and the relative performance of equal- and value-weighted portfolios varies over time \citep{taljaard2021equal}. We therefore do not regard either scheme as the correct one; instead, H2 asks whether the advantage of \MRCR{} persists under both allocation rules. Differences between the schemes may arise from differential exposure to smaller and larger firms---an explanation that is plausible given the concentration of machine-learning predictability in small stocks \citep{avramov2023machine} and the size pattern of APS-Tree (Section~\ref{sec:monthly-benchmarks}), but that requires direct evidence. H2 accordingly has two parts: (a)~the H1 tests hold under both value weighting (value-weighted regressions and portfolios) and equal weighting; and (b)~the size explanation is tested directly by estimating \eqref{eq:fm} within market-capitalisation terciles, with $E[\gamma_{t}] > 0$ expected within the largest tercile and a larger coefficient among smaller firms if size exposure accounts for differences between the schemes.

\paragraph{H3: the incremental information originates in the daily resolution of the price path.} A neural network may add to a linear model simply because it is non-linear \citep{gu2020empirical}. H3 states that the incremental information arises instead from observing the price path at daily resolution: H1 continues to hold when $z$ includes (a)~the best tree-based specification estimated on the monthly features and (b)~\MRCR{} (monthly), the same architecture trained on monthly inputs only. Should H3 fail, the gain would reflect generic flexibility; should it hold, the gain reflects information that monthly sampling discards \citep{ghysels2006predicting}. From an economic perspective, if information diffuses gradually and investor attention is limited \citep{hong1999unified,dellavigna2009investor}, the short-horizon footprint of trading may forecast subsequent returns; our tests are predictive and do not identify this mechanism. Regime dependence is left to future work.

\section{Machine-learning framework}\label{sec:framework}

\paragraph{Role of the monthly models.} Regularised linear models (OLS and ridge) and tree-based models (random forest and XGBoost), estimated on the monthly APS features, form the machine-learning benchmarks for \MRCR{}, following the standard comparison of linear and non-linear learners in return prediction \citep{gu2020empirical}. The two families answer different questions. The linear models measure how far a weighted sum of the features can go, and the tree models test whether non-linearities and interactions among the same features add information. These models use the same price history as \MRCR{} but sample it once a month, so they define what monthly sampling can deliver. Because each is a comparator for the network, all are estimated under a protocol designed to keep them strong and free of look-ahead, and the choices that define it are set out below.

\subsection{Experimental design}\label{sec:grid}

The monthly models form a complete grid: four algorithms (OLS, ridge, random forest and XGBoost), four feature sets, three COVID treatments, four retraining regimes and two refit cadences, which gives 384 experiments. Each experiment is evaluated through four portfolio types (long-only and long--short, unhedged and beta-hedged), so the grid generates 1,536 portfolios, each formed under value and equal weighting. Predictions depend only on the model, features, treatment, regime and cadence, so the 384 experiments rest on 336 distinct sets of fits: the regime frozen on data to 2016 never refits, and its 6- and 12-month cadences share the same predictions. Cells that are degenerate by construction are flagged and still run, so that no result is dropped silently. Every fit passes an assertion that no training observation postdates the forecast origin, and any violation stops the run.

\begin{figure}[tbp]
  \centering
  \includegraphics[width=\textwidth]{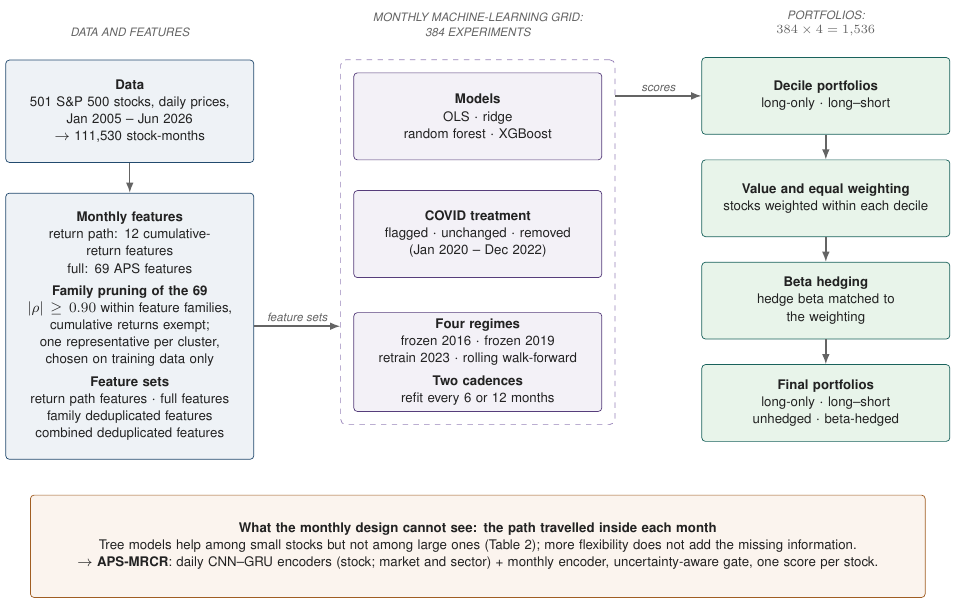}
  \caption{The monthly machine-learning framework and the step to \MRCR{}. Four monthly feature sets enter a grid of four learners, three COVID treatments and four retraining regimes; the scores are formed into decile portfolios under value and equal weighting. The path within each month is not visible to this design, which \MRCR{} is built to use.}
  \label{fig:framework}
\end{figure}

\subsection{Family pruning}\label{sec:pruning}

The 69 monthly features overlap heavily: many moving-average, range and volatility measures are near-copies of one another. Near-duplicate columns inflate the variance of OLS estimates, cause ridge to spread weight evenly across copies of the same signal, and divide a tree's credit for that signal among its copies. Two reduced feature sets are therefore constructed in addition to the full set and the twelve return-path features. The \emph{family} set clusters correlated features within each of the eight economic families described in Appendix~\ref{app:features}. The \emph{combined} set applies that step first and then removes any remaining near-duplicates across family boundaries. In both, two features share a cluster when their absolute correlation is at least 0.90 (transitively, through the correlation graph), and the feature kept from each cluster is the one with the highest absolute rank IC with next-month returns. This selection is restricted to training data. The twelve cumulative-return features ($\mathit{CR}_{1}$--$\mathit{CR}_{12}$) are exempt from pruning because they are the most direct description of a stock's recent price history. They are the basic foundation of the monthly price record: each $\mathit{CR}_{k}$ records the return earned over the first $k$ months of the trailing year.

\subsection{COVID windows}\label{sec:covid}

The period from January 2020 to December 2022 is treated separately because the market's behaviour in it differs sharply from the rest of the sample, a difference attributable to the COVID-19 pandemic. The window is fixed in advance, and the models are estimated under three treatments of it so that no conclusion depends on how it is handled. A dummy variable marks the period (\emph{flagged}), which lets a model separate the regime from the signal; the months are retained as they are (\emph{unchanged}), which shows what an unadjusted estimation delivers; or they are deleted (\emph{removed}), which tests whether the results depend on the period at all. Removal applies to training and evaluation alike, since each row's target is that month's own return.

\subsection{Walk-forward estimation}\label{sec:walkforward}

The monthly models are estimated under four retraining regimes, which differ in how long a fitted model is kept before it is re-estimated: fitted once on data to 2016; fitted once on data to 2019; fitted on data to 2019 and re-estimated from 2023; and re-estimated continuously every 6 or 12 months. The regimes are compared so that no result rests on a single assumption about how often a model is updated. Training windows always expand and never roll, so each estimation uses all earlier history.

\subsection{Value and equal weighting}\label{sec:weighting}

The same signals are turned into portfolios under two allocation rules. Under equal weighting every stock in a decile has the same weight. Under value weighting each stock's weight is proportional to its market capitalisation at the start of the holding month, the unadjusted closing price times the latest share count public at that date.

\subsection{Beta hedging}\label{sec:hedging}

A decile portfolio carries market exposure that is unrelated to the signal, and the beta-hedged versions remove it. Each stock's beta is estimated on a trailing 36-month window (at least 24 observations) and lagged one month, so the hedge for month $t$ uses returns only through $t-1$. The hedge ratio is the weighted average beta of the portfolio's members. The hedge is matched to the weighting scheme: value-weighted portfolios are hedged against the value-weighted market and equal-weighted portfolios against the equal-weighted market, with betas estimated against the same market.

\subsection{From monthly inputs to daily inputs}\label{sec:monthly-to-daily}

Every monthly model, from OLS to gradient-boosted trees, sees a stock only through month-end observations: the daily prices from which the features are built are aggregated to monthly values before any model is fitted. Whether the information discarded in that aggregation helps to forecast next month's return is a question that no monthly model can answer, however flexible its learner. Once all 69 features are used, tree-based learners do not improve on linear ones (all-stock IC of 0.017--0.021 against 0.021; Table~\ref{tab:monthly}), which suggests that the limit lies in the inputs and not in the learner. The daily history from which the monthly features are computed is therefore the natural next input.

\paragraph{Daily inputs in the same framework.} The first step keeps the learners and changes the inputs. Ridge and XGBoost are fitted on the network's own daily data (the 18 daily series of the stock and the 12 of its market and sector, over the same 60 trading days), with each series reduced to four summary statistics, its last value and its 5-, 20- and 60-day means (120 columns), together with the 69 monthly features. They attain ICs of 0.032 and 0.024 (Table~\ref{tab:ic}), so daily inputs help even in this compressed form.

\paragraph{What summarising leaves out.} The summaries fix in advance the horizons over which to average, and an average does not distinguish a stock that rose early in the window and faded late from one that did the reverse. Giving a tabular model the full window instead would mean 1,800 columns per stock-month (60 days of 30 series), with a separate coefficient for each day of each series. A convolutional filter avoids this by applying one pattern detector at every position of the window, and the recurrent layer then reads the detector's output in order. The representation is thereby learned from the data and not specified in advance.

\paragraph{Adding one element at a time.} The encoder of the stock's daily prices was tested alone first, and it attains an IC of only 0.010 (Table~\ref{tab:ic}). The monthly features were then added as a second branch, so that the network begins from what the monthly models already capture. An encoder of the stock's co-movement with its market and sector was added next, and last a gate that weights the branches by stock according to the confidence of each. Each addition was a pre-specified comparison with the model before it.

\MRCR{} carries this reasoning into a single architecture: encoders that read the last 60 trading days in order, a monthly encoder that preserves what the benchmarks above capture, and a gate that decides for each stock which branch to trust (Section~\ref{sec:architecture}). Its rank correlation with next-month returns is more than twice that of APS-Linear (0.032 against 0.014; Table~\ref{tab:ic}). Its unhedged long--short Sharpe ratios (0.86 value-weighted, 0.90 equal-weighted) exceed those of the linear models in Table~\ref{tab:ic}, including the ridge on daily summaries (0.39 and 0.51) and APS-Linear (0.84 and 0.44). Its ranking also retains information about returns after the best linear and tree-based specifications of the monthly features are controlled for (Section~\ref{sec:results}).

\section{\MRCR{}: multi-resolution architecture and training}\label{sec:architecture}

\subsection{Input representations and prediction target}\label{sec:inputs}

For stock $i$ and forecast month $t$, all inputs are known at the last close of month $t-1$: $X_{i,t}^{P} \in \R^{60 \times 18}$, the stock's last 60 trading days of 18 daily features (log return, intraday and overnight returns, range, close location, volume surprise and change, 20-day volatility, 60-day drawdown, 5- and 20-day momentum, RSI, MACD and histogram, Bollinger \%B, ATR, distance from the 50-day average, trend efficiency); $X_{i,t}^{C} \in \R^{60 \times 12}$, its co-movement with the market and sector (market return, relative return, dispersion, market volatility, rolling correlations and beta, sector-relative return and momentum, idiosyncratic volatility); and $x_{i,t}^{A} \in \R^{69}$, the 69 monthly APS features (Appendix~\ref{app:features}). Features are standardised with training-period moments and clipped at $\pm 5$. The target $y_{i,t}$ is the normal score of the stock's rank by next-month return within month $t$.

\subsection{Architecture: multi-resolution encoding and uncertainty-aware fusion}\label{sec:fusion}

\begin{figure}[tbp]
  \centering
  \includegraphics[width=\textwidth]{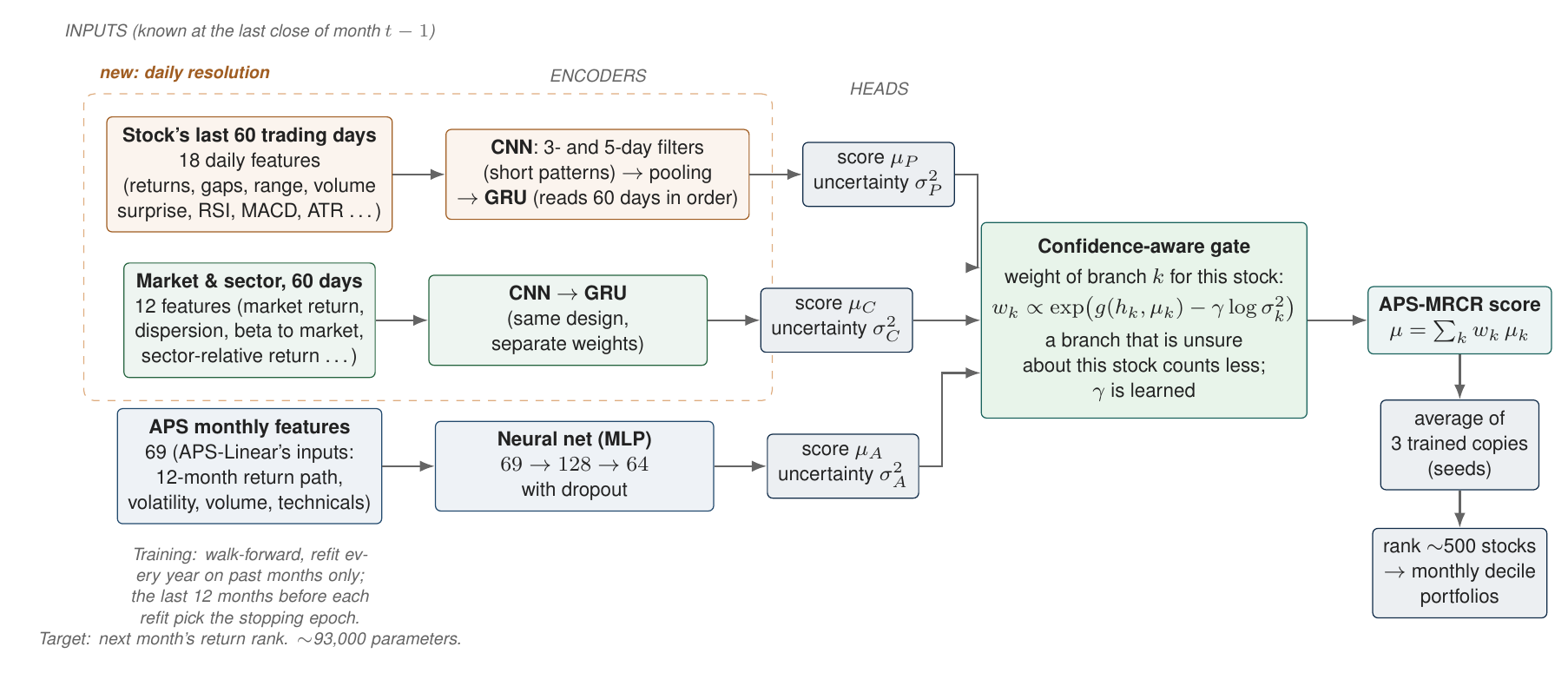}
  \caption{\MRCR{}. Two convolutional--recurrent encoders process daily data and a feed-forward encoder processes the monthly features; each branch produces a forecast and a predictive variance, and an uncertainty-aware gate combines them at the stock level.}
  \label{fig:architecture}
\end{figure}

\begin{figure}[tbp]
  \centering
  \includegraphics[width=\textwidth]{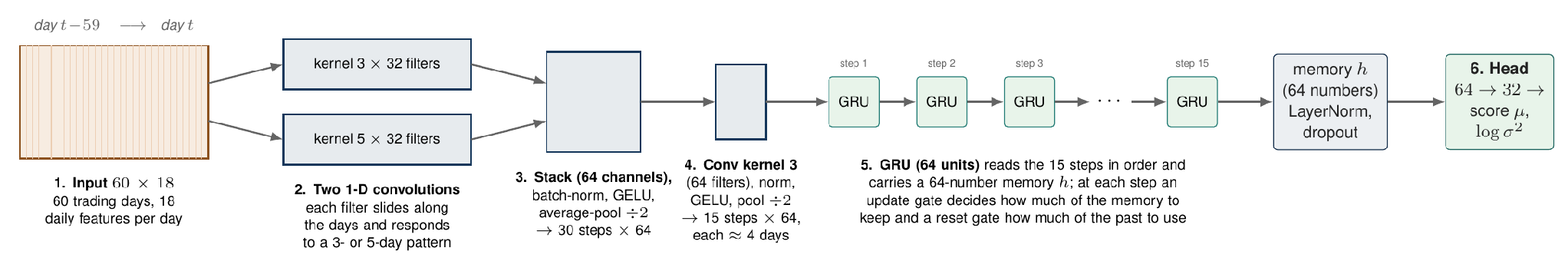}
  \caption{A convolutional--recurrent encoder (stock branch), with tensor dimensions at each stage.}
  \label{fig:encoder}
\end{figure}

\paragraph{Sequence encoders.} Each daily input is encoded by
\begin{equation}\label{eq:encoder}
\begin{aligned}
  U &= \GELU\!\big(\BN\big[\Conv_{3}(X)\,\|\,\Conv_{5}(X)\big]\big), \qquad U' = \Pool_{2}(U),\\
  V &= \Pool_{2}\!\big(\GELU\big(\BN\big[\Conv_{3}(U')\big]\big)\big) \in \R^{15 \times 64},\\
  h_{s} &= \GRU(v_{s}, h_{s-1}), \quad s = 1,\ldots,15, \qquad e = \LN(h_{15}),
\end{aligned}
\end{equation}
with the standard GRU update
\begin{equation}\label{eq:gru}
\begin{gathered}
  z_{s} = \sigma(W_{z}v_{s} + U_{z}h_{s-1}), \qquad
  r_{s} = \sigma(W_{r}v_{s} + U_{r}h_{s-1}),\\
  \tilde{h}_{s} = \tanh\!\big(Wv_{s} + U(r_{s} \odot h_{s-1})\big), \qquad
  h_{s} = (1 - z_{s}) \odot h_{s-1} + z_{s} \odot \tilde{h}_{s}.
\end{gathered}
\end{equation}
Parallel kernels of three and five days detect short local patterns (gaps that fade, volume-backed reversals, runs of strong closes); two stride-2 average poolings turn 60 noisy days into 15 steps of about four days; the GRU reads them in order and keeps a 64-unit memory (Figure~\ref{fig:encoder}). Convolutions supply local pattern detection without order; the recurrent unit supplies order and memory, which it learns poorly from long noisy series alone \citep{bai2018empirical}. The stock encoder uses 32 filters per kernel, the market encoder 16.

\paragraph{Monthly branch.}
\begin{equation}\label{eq:monthly}
  e^{A} = \LN\!\Big(W_{2}\, \Drop\big(\GELU\big(W_{1}\, \Drop(x^{A})\big)\big)\Big),
\end{equation}
with 128 and 64 units.

\paragraph{Heads and confidence-aware gate.} Each branch $k \in \{P, C, A\}$ has a head giving a score $\mu_{k}$ and a log-variance $\log\sigma_{k}^{2}$. The fused score is
\begin{equation}\label{eq:gate}
  \mu = \sum_{k} w_{k}\,\mu_{k}, \qquad
  w_{k} = \frac{\exp(\ell_{k})}{\sum_{j}\exp(\ell_{j})}, \qquad
  \ell_{k} = g_{k}(e_{k}, \mu_{k}) - \gamma \log\sigma_{k}^{2},
\end{equation}
where $g_{k}$ is a small network and $\gamma = \softplus(\cdot)$ is learned, initialised at one (inverse-variance weighting). A branch that reports high uncertainty for a stock receives less weight for that stock. The fitted $\gamma$ lies between 0.93 and 1.01 in all 30 fits. The network has 93,114 parameters (stock encoder 42,368; market encoder 23,744; monthly branch 17,344; heads and gates 9,658).

\subsection{Training objective and estimation procedure}\label{sec:training}

The loss is
\begin{equation}\label{eq:loss}
  \mathcal{L} = \MSE(\mu, y) + \frac{1}{2}\cdot\frac{1}{3}\sum_{k}\Big[\MSE(\mu_{k}, y) + \tfrac{1}{2}\Big(\log\sigma_{k}^{2} + \big(y - \sg[\mu_{k}]\big)^{2}/\sigma_{k}^{2}\Big)\Big],
\end{equation}
where $\sg$ stops the gradient so that the variance heads do not distort the least-squares score \citep{seitzer2022pitfalls}. We use AdamW (learning rate $10^{-3}$, weight decay $10^{-4}$), batches of 512 stocks, at most 12 epochs of 80 steps, gradient clipping at 1, and dropout of 0.2. The model is refit every January on all earlier months; the last 12 months before each refit form a validation block that selects the stopping epoch by rank correlation. Three independently seeded networks are averaged \citep{lakshminarayanan2017simple}. No hyperparameter was tuned on test data.

\section{Empirical design}\label{sec:design}

\paragraph{Data.} The universe is the 501 current S\&P 500 constituents, with daily prices from January 2005 to June 2026 aggregated to 111,530 stock-months. The test period runs from January 2017 to June 2026 (114 months, 55,459 stock-months). Market capitalisations are point in time. Six evaluation windows combine three test periods (full history from 2017, from 2020, and post-COVID from 2023) with three treatments of the COVID period (flagged by a dummy, unchanged, or removed). Each window has four portfolio types (long-only and long--short deciles, unhedged and beta-hedged) under value and equal weighting: 48 categories. Costs are 10 basis points per side.

\paragraph{Benchmarks.} In each category the \emph{best linear model} is the OLS or ridge specification with the highest net Sharpe ratio among about 30 (four feature sets and several estimation schemes under the window's COVID treatment, plus three ridge models from the daily-input evaluation), and the \emph{best momentum book} is the best of 12-month, 6-month and volatility-adjusted momentum. Both are chosen after observing the test period, which makes them deliberately strong benchmarks. The best tree model (XGBoost or random forest) is chosen the same way. \MRCR{} (monthly) is fixed in advance: all 69 features, yearly walk-forward training, the window's COVID treatment.

\paragraph{Tests.} Stock-level: Fama--MacBeth regressions \eqref{eq:fm} with nested control sets, weighted least squares with market-capitalisation weights for value-weighted results. Portfolio-level: spanning regressions of the \MRCR{} book on the best linear book, the best momentum book and the market \citep{huberman1987mean,barillas2017which}; Sharpe-ratio differences \citep{jobson1981performance,memmel2003performance}; and fixed rank blends of a linear specification with \MRCR{}. To distinguish descriptive improvement from statistical reliability \citep{harvey2016and}, we treat the stock-level tests of a single pre-specified model as confirmatory and the blend results, which report the best blend observed among approximately 1,000 per category, as exploratory.

\section{Results}\label{sec:results}

\subsection{Predictive accuracy}\label{sec:accuracy}

\begin{table}[tbp]
  \centering
  \small
  \caption{Rank correlation (IC) of one pre-specified model per row with next-month returns, and net Sharpe ratio of its unhedged long--short decile portfolio, January 2017 to June 2026}
  \label{tab:ic}
  \begin{tabular}{@{}lccccc@{}}
    \toprule
    & & & IC, & \multicolumn{2}{c}{Net Sharpe ratio} \\
    \cmidrule(l){5-6}
    Model & IC & $t$ & largest third & Value & Equal \\
    \midrule
    \textbf{\MRCR{}} (daily + monthly, gated) & 0.032 & 2.79\sym{***} & 0.021 & 0.86 & 0.90 \\
    \MRCR{} (monthly inputs only)        & 0.024 & 2.53\sym{**}  & --     & --   & --   \\
    \MRCR{}-Wide (+ linear branch)       & 0.021 & 1.86\sym{*}   & 0.005  & 0.56 & 0.66 \\
    CNN--GRU, daily prices only          & 0.010 & 0.76          & $-$0.009 & 0.09 & 0.44 \\
    Ridge, daily summaries + APS         & 0.032 & 2.71\sym{***} & 0.023  & 0.39 & 0.51 \\
    XGBoost, daily summaries + APS       & 0.024 & 2.08\sym{**}  & 0.024  & 0.85 & 0.65 \\
    APS-Linear (walk-forward ridge)      & 0.014 & 1.44          & 0.011  & 0.84 & 0.44 \\
    APS-Tree (walk-forward XGBoost)      & 0.021 & 2.17\sym{**}  & 0.017  & 0.16 & 0.62 \\
    Momentum, 12 months                  & 0.014 & 0.96          & 0.016  & 0.39 & 0.39 \\
    Momentum, 6 months                   & 0.013 & 1.12          & 0.017  & 0.54 & 0.44 \\
    \bottomrule
  \end{tabular}
  \tabnote{Newey--West $t$-statistics; \sym{*}, \sym{**}, \sym{***} denote significance at 10\%, 5\% and 1\%. Paired monthly IC differences: \MRCR{} minus walk-forward ridge $+0.018$ ($t = 2.16$); minus walk-forward XGBoost $+0.012$ ($t = 1.05$).}
\end{table}

\MRCR{} attains the highest rank correlation of all models considered (Table~\ref{tab:ic}), more than twice that of APS-Linear and of momentum, and the difference relative to the walk-forward linear specification is significant ($t = 2.16$). The multi-resolution design is essential: the daily price encoder on its own attains an IC of only 0.010, and the monthly-input version of the architecture, although it also ranks well, carries information distinct from that of \MRCR{} (Section~\ref{sec:h3}).

In the context of cross-sectional asset pricing, the information coefficient measures the association between a predictor's cross-sectional ranking and subsequently realised returns. Its relevance lies in the ability of a signal to correctly rank securities according to their subsequently realised returns, rather than to predict the absolute magnitude of each security's return. An improvement in IC therefore indicates a stronger ordering of the cross-section, which can translate into greater separation between the securities selected for long and short positions. However, the relationship between IC and realised portfolio performance is not one-to-one, since the latter also depends on portfolio construction, weighting, volatility and correlations among constituent returns. The portfolio analysis that follows is therefore necessary to establish whether the improvement in ranking translates into economically meaningful investment performance.

\subsection{The monthly benchmarks: APS-Linear and APS-Tree}\label{sec:monthly-benchmarks}

Because the monthly forms of APS define the benchmarks for H1 and H2, we first summarise their behaviour. In each window, 48 to 64 specifications, comprising four algorithms (OLS, ridge, random forest and XGBoost), four feature sets and the estimation schemes described in Appendix~\ref{app:features}, are evaluated. The best specification in each category is then compared with the best momentum strategy (Table~\ref{tab:monthly}, Panel~A). Under value weighting the best monthly specification earns positive alpha relative to momentum in all 24 categories, significant at the 5\% level in 20, and an equal combination with momentum raises momentum's net Sharpe ratio in all 24; over the full sample the best value-weighted specification is typically a ridge regression. The tree-based specifications display a pronounced size gradient (Panel~B): on the twelve return-path features they rank the smallest third of the index well (IC of approximately 0.03) but the largest third poorly (0.003--0.010), whereas the linear specifications on all 69 features rank the largest third as accurately as the smallest. This gradient motivates part (b) of H2.

\begin{table}[tbp]
  \centering
  \small
  \caption{The monthly forms of APS}
  \label{tab:monthly}
  \begin{tabular}{@{}lcccccc@{}}
    \multicolumn{7}{@{}l}{\textit{Panel A. Best APS-Linear/APS-Tree specification per category relative to the best momentum strategy}}\\
    \toprule
    Weighting & $\alpha > 0$ & $t > 1.96$ & $t > 1.645$ & 50/50 raises Sharpe & $\alpha$, \%/yr & Mean Sharpe \\
    \midrule
    Value & 24/24 & 20/24 & 24/24 & 24/24 & 7.3--21.5 & 1.16 \\
    Equal & 24/24 & 16/24 & 22/24 & 22/24 & 3.4--16.8 & 1.20 \\
    \bottomrule
  \end{tabular}

  \bigskip
  \begin{tabular}{@{}llcccc@{}}
    \multicolumn{6}{@{}l}{\textit{Panel B. Mean monthly rank IC by market-capitalisation tercile}}\\
    \toprule
    Model & Features & Smallest third & Middle third & Largest third & All stocks \\
    \midrule
    APS-Linear (OLS)         & 69 features    & 0.022 & 0.011 & 0.022    & 0.021 \\
    APS-Linear (ridge)       & 69 features    & 0.022 & 0.011 & 0.022    & 0.021 \\
    APS-Tree (XGBoost)       & 69 features    & 0.018 & 0.018 & 0.011    & 0.017 \\
    APS-Tree (random forest) & 69 features    & 0.019 & 0.021 & 0.017    & 0.021 \\
    \addlinespace
    APS-Linear (OLS)         & 12 return-path & 0.003 & 0.001 & $-$0.029 & $-$0.007 \\
    APS-Linear (ridge)       & 12 return-path & 0.003 & 0.001 & $-$0.029 & $-$0.007 \\
    APS-Tree (XGBoost)       & 12 return-path & 0.033 & 0.029 & 0.010    & 0.025 \\
    APS-Tree (random forest) & 12 return-path & 0.031 & 0.030 & 0.003    & 0.023 \\
    \bottomrule
  \end{tabular}
  \tabnote{Panel A reports the alpha over the best momentum portfolio and the market, on gross returns.}
\end{table}

\subsection{H1: incremental information beyond momentum and APS-Linear}\label{sec:h1}

\begin{table}[tbp]
  \centering
  \footnotesize
  \setlength{\tabcolsep}{2.6pt}
  \caption{Fama--MacBeth regressions: $t$-statistic of the \MRCR{} coefficient under nested control sets}
  \label{tab:fm}
  \resizebox{\textwidth}{!}{%
  \begin{tabular}{@{}lcccccccc@{}}
    \toprule
    & \multicolumn{2}{c}{Base controls} & + Best & + Best linear & + Best linear & \multicolumn{3}{c}{All controls} \\
    \cmidrule(lr){2-3}\cmidrule(l){7-9}
    & Spread & $t$ & linear & + best tree & + \MRCR{} & $t$ & $t$ & $t$ \\
    Window & \%/mo & (\MRCR{}) & & & (monthly) & (\MRCR{}) & (linear) & (monthly) \\
    & (1) & (2) & (3) & (4) & (5) & (6) & (7) & (8) \\
    \midrule
    \multicolumn{9}{@{}l}{\textit{Value weighted (WLS)}} \\
    W1 Full, COVID flagged    & 1.52 & 2.90\sym{***} & 2.51\sym{**}  & 2.24\sym{**}  & 2.08\sym{**}  & 1.71\sym{*}   & 0.92 & 1.64 \\
    W2 Full, COVID unchanged  & 1.52 & 2.90\sym{***} & 2.51\sym{**}  & 2.31\sym{**}  & 2.31\sym{**}  & 2.05\sym{**}  & 1.58 & 0.33 \\
    W3 Full, COVID removed    & 1.93 & 3.34\sym{***} & 3.23\sym{***} & 3.47\sym{***} & 2.49\sym{**}  & 2.63\sym{***} & 0.38 & 2.46\sym{**} \\
    W4 2020+, COVID flagged   & 1.82 & 2.52\sym{**}  & 2.02\sym{**}  & 1.85\sym{*}   & 1.79\sym{*}   & 1.60          & 0.55 & 1.22 \\
    W5 2020+, COVID unchanged & 1.82 & 2.52\sym{**}  & 2.02\sym{**}  & 1.92\sym{*}   & 1.88\sym{*}   & 1.88\sym{*}   & 1.14 & 0.07 \\
    W6 Post-COVID             & 2.85 & 3.13\sym{***} & 2.78\sym{***} & 2.99\sym{***} & 2.53\sym{**}  & 2.67\sym{***} & 1.27 & 0.49 \\
    \addlinespace
    \multicolumn{9}{@{}l}{\textit{Equal weighted (OLS)}} \\
    W1 Full, COVID flagged    & 1.46 & 3.57\sym{***} & 3.30\sym{***} & 3.15\sym{***} & 3.40\sym{***} & 3.28\sym{***} & 0.29 & $-$0.06 \\
    W2 Full, COVID unchanged  & 1.46 & 3.57\sym{***} & 3.30\sym{***} & 3.09\sym{***} & 3.01\sym{***} & 2.87\sym{***} & 0.27 & 0.03 \\
    W3 Full, COVID removed    & 1.42 & 3.68\sym{***} & 3.60\sym{***} & 3.11\sym{***} & 3.17\sym{***} & 2.93\sym{***} & 1.48 & 0.08 \\
    W4 2020+, COVID flagged   & 1.70 & 3.07\sym{***} & 3.22\sym{***} & 2.76\sym{***} & 2.82\sym{***} & 2.62\sym{***} & 1.08 & $-$0.23 \\
    W5 2020+, COVID unchanged & 1.70 & 3.07\sym{***} & 3.22\sym{***} & 2.71\sym{***} & 2.58\sym{***} & 2.44\sym{**}  & 1.04 & $-$0.12 \\
    W6 Post-COVID             & 1.83 & 3.18\sym{***} & 3.04\sym{***} & 2.82\sym{***} & 2.93\sym{***} & 2.80\sym{***} & 1.76\sym{*} & $-$0.60 \\
    \bottomrule
  \end{tabular}}
  \tabnote{All specifications include twelve- and six-month momentum, the previous month's return and size. Columns (2)--(3) test H1; columns (4)--(8) test H3. Monthly cross-sectional regressions on ranks scaled to $\pm 0.5$; Newey--West $t$-statistics (three lags); \sym{*}, \sym{**}, \sym{***} denote significance at 10\%, 5\% and 1\%. Spread: top-minus-bottom monthly return of the \MRCR{} rank under the base controls.}
\end{table}

\begin{table}[tbp]
  \centering
  \footnotesize
  \setlength{\tabcolsep}{4pt}
  \caption{Summary of Table~\ref{tab:fm}: number of windows (of six) in which the coefficient is significant at the 5\% (10\%) level}
  \label{tab:fm-summary}
  \begin{tabular}{@{}lcccccccc@{}}
    \toprule
    & \multicolumn{5}{c}{\MRCR{} coefficient, controls} & \multicolumn{3}{c}{Control coefficients, all controls} \\
    \cmidrule(lr){2-6}\cmidrule(l){7-9}
    Weighting & Base & + linear & + linear, tree & + linear, monthly & All & Linear & Tree & \MRCR{} (monthly) \\
    \midrule
    Value & 6/6 (6/6) & 6/6 (6/6) & 4/6 (6/6) & 4/6 (6/6) & 3/6 (5/6) & 0/6 (0/6) & 0/6 (0/6) & 1/6 (1/6) \\
    Equal & 6/6 (6/6) & 6/6 (6/6) & 6/6 (6/6) & 6/6 (6/6) & 6/6 (6/6) & 0/6 (1/6) & 0/6 (1/6) & 0/6 (0/6) \\
    \bottomrule
  \end{tabular}
\end{table}

\paragraph{The stock-level evidence supports H1.} Under the base controls, the highest-ranked stock according to \MRCR{} outperforms the lowest-ranked stock by 1.4--2.9\% per month ($t$ between 2.5 and 3.7). Adding the best APS-Linear score leaves the coefficient significant in all six windows under both weighting schemes ($t$ of 2.0--3.2 under value weighting and 3.0--3.6 under equal weighting), whereas the linear score is not significant in any window (Tables~\ref{tab:fm} and~\ref{tab:fm-summary}). Conditional on \MRCR{}, the linear specification therefore contributes no additional explanatory power at the stock level.

The Fama--MacBeth results are important because they evaluate the signal within the cross-section of stocks after accounting for other observable return predictors. In this setting, the positive coefficient on \MRCR{} represents a conditional association between the model's ranking and subsequent returns, holding the included characteristics and competing signals constant. Its persistence after the inclusion of APS-Linear and momentum suggests that the signal is not simply proxying for conventional price-based predictors. This is particularly relevant to the interpretation of machine-learning models in asset pricing: a model's contribution should be assessed by the additional information it provides conditional on established predictors, rather than by its standalone predictive performance. Although this does not establish a causal relationship or identify a distinct risk premium, it provides evidence of incremental cross-sectional return predictability.

\begin{table}[tbp]
  \centering
  \small
  \caption{Portfolio-level incremental value across the 24 categories of each weighting scheme}
  \label{tab:portfolio}
  \begin{tabular}{@{}lcc@{}}
    \toprule
    & Value weight & Equal weight \\
    \midrule
    \multicolumn{3}{@{}l}{\textit{One fixed \MRCR{} (no selection)}} \\
    Alpha over best momentum book $> 0$                    & 24/24 & 24/24 \\
    Alpha over best linear + best momentum + market $> 0$  & 21/24 & 23/24 \\
    50/50 with best linear book raises its net Sharpe      & 17/24 & 18/24 \\
    50/50 with best momentum book raises its net Sharpe    & 24/24 & 20/24 \\
    \addlinespace
    \multicolumn{3}{@{}l}{\textit{Best observed APS-Linear + \MRCR{} blend per category (exploratory)}} \\
    Higher net Sharpe than best linear and best momentum   & 24/24 & 24/24 \\
    Beats its own linear partner (net Sharpe)              & 24/24 & 24/24 \\
    \quad significant at 5\% (Jobson--Korkie--Memmel)      & 2/24  & 23/24 \\
    Alpha over best momentum significant at 5\%            & 20/24 & 24/24 \\
    Mean net Sharpe: blend / best linear / best momentum   & 1.28 / 1.05 / 0.73 & 1.47 / 1.02 / 0.93 \\
    \bottomrule
  \end{tabular}
  \tabnote{Alphas on gross returns; Sharpe ratios net of 10 basis points. Benchmarks are the best member of their pool in each category, selected on the test period; the full set of portfolio statistics is in Appendix~\ref{app:robustness}.}
\end{table}

\paragraph{The portfolio-level evidence is consistent with H1.} The alpha of \MRCR{} in the spanning regression \eqref{eq:spanning}, relative to the best linear portfolio, the best momentum portfolio and the market, is positive in 44 of 48 categories, averaging 3.7--3.9\% per year (Table~\ref{tab:portfolio}). Relative to momentum alone it is positive in all 48 categories. Combining \MRCR{} with the best linear portfolio in equal proportions raises that portfolio's net Sharpe ratio in 35 of 48 categories, and combining it with momentum raises momentum's in 44 of 48. Category-level statistics, including the significance of individual spanning regressions, are reported in Appendix~\ref{app:robustness}.

\subsection{H2: persistence across weighting schemes and the role of firm size}\label{sec:h2}

\begin{table}[tbp]
  \centering
  \small
  \caption{Fama--MacBeth regressions within market-capitalisation terciles (equal-weighted OLS), controlling for the best APS-Linear score and the base controls}
  \label{tab:terciles}
  \begin{tabular}{@{}lccccccc@{}}
    \toprule
    & \multicolumn{2}{c}{Smallest third} & \multicolumn{2}{c}{Middle third} & \multicolumn{2}{c}{Largest third} & Linear $t$ \\
    \cmidrule(lr){2-3}\cmidrule(lr){4-5}\cmidrule(lr){6-7}
    Window & \%/mo & $t$ & \%/mo & $t$ & \%/mo & $t$ & (largest) \\
    \midrule
    W1 Full, COVID flagged  & 2.00 & 3.25\sym{***} & 1.21 & 2.35\sym{**} & 0.80 & 2.19\sym{**}  & 1.40 \\
    W2 Full, COVID unchanged & 2.00 & 3.25\sym{***} & 1.21 & 2.35\sym{**} & 0.80 & 2.19\sym{**}  & 1.40 \\
    W3 Full, COVID removed  & 1.79 & 3.45\sym{***} & 0.81 & 1.71\sym{*}  & 1.14 & 2.59\sym{***} & 1.47 \\
    W4 2020+, COVID flagged & 2.19 & 2.98\sym{***} & 1.35 & 2.40\sym{**} & 1.11 & 2.19\sym{**}  & 0.41 \\
    W5 2020+, COVID unchanged & 2.19 & 2.98\sym{***} & 1.35 & 2.40\sym{**} & 1.11 & 2.19\sym{**}  & 0.41 \\
    W6 Post-COVID           & 1.81 & 2.44\sym{**}  & 1.06 & 1.56         & 1.53 & 2.18\sym{**}  & 1.13 \\
    \bottomrule
  \end{tabular}
  \tabnote{Newey--West $t$-statistics; \sym{*}, \sym{**}, \sym{***} denote significance at 10\%, 5\% and 1\%.}
\end{table}

\paragraph{(a) Persistence across weighting schemes.} The stock-level incremental information is present under both allocation rules: the \MRCR{} coefficient is significant in all six windows in value-weighted regressions and in all six in equally weighted regressions (Table~\ref{tab:fm-summary}). The portfolio consequences differ in magnitude. Combined with a linear specification at fixed weights, \MRCR{} raises that specification's net Sharpe ratio in all 48 categories; the improvement is statistically significant in 23 of 24 equal-weighted and 2 of 24 value-weighted categories, a difference that part (b) traces to firm size (Table~\ref{tab:portfolio}).

\paragraph{(b) Firm size.} The within-tercile regressions indicate that this difference reflects firm-size exposure rather than an artefact of either scheme. The \MRCR{} coefficient is largest among the smallest third of the index (1.8--2.2\% per month, $t$ 2.4--3.4) and smaller, but still significant, within the largest third in all six windows (0.8--1.5\% per month, $t$ 2.2--2.6), where the linear score is not significant (Table~\ref{tab:terciles}). Equal weighting assigns greater weight to the smaller firms in which the signal is strongest, which accounts for its larger portfolio gains, while the persistence of the signal among the largest firms explains why it remains present under value weighting. This contrasts with APS-Tree, whose ranking accuracy deteriorates sharply in the largest tercile (Table~\ref{tab:monthly}); the concern that machine-learning predictability is confined to small stocks \citep{avramov2023machine} does not apply to the multi-resolution signal. H2 is therefore supported.

\subsection{H3: the role of daily resolution}\label{sec:h3}

\paragraph{H3 is supported} (Table~\ref{tab:fm}, columns 4--8). Controlling for the best tree-based specification, the coefficient on \MRCR{} remains significant in all six equal-weighted windows at the 5\% level and in all six value-weighted windows at the 10\% level, whereas the tree-based coefficient is not significant at the 5\% level in any window. Controlling instead for \MRCR{} (monthly) yields the same result, and \MRCR{} (monthly) itself is not significant in any equal-weighted window. With all controls included simultaneously, \MRCR{} remains significant in every equal-weighted window and in five of six value-weighted windows at the 10\% level. The information contributed by the daily encoders is therefore reproduced neither by a non-linear model of the monthly features nor by the same architecture trained on monthly inputs.

This finding is consistent with the broader distinction between information frequency and decision frequency in financial markets. Temporal aggregation converts a sequence of daily observations into a monthly summary, potentially removing information about the ordering, persistence and reversal of price movements within the period. Consequently, two securities with similar monthly returns may have followed materially different daily price paths and exhibited different patterns of trading activity. These differences may be relevant to subsequent return formation even when the aggregate monthly outcomes appear similar. By retaining daily observations while maintaining a monthly investment horizon, \MRCR{} tests whether information lost through temporal aggregation has incremental value for cross-sectional prediction. The results suggest that the frequency at which financial information is observed can matter independently of the frequency at which investment decisions are implemented.

\begin{table}[tbp]
  \centering
  \small
  \caption{Best observed blend per category using the monthly-input network (\MRCR{} (monthly), combined with each of the 336 APS-Linear and APS-Tree specifications) compared with the corresponding blend using \MRCR{}}
  \label{tab:ablation}
  \begin{tabular}{@{}lcccc@{}}
    \toprule
    & \multicolumn{2}{c}{APS + \MRCR{} (monthly)} & \multicolumn{2}{c}{APS + \MRCR{}} \\
    \cmidrule(lr){2-3}\cmidrule(l){4-5}
    Weighting & Beats both & Mean Sharpe & Beats both & Mean Sharpe \\
    \midrule
    Value & 18/24 & 1.13 & 24/24 & 1.28 \\
    Equal & 12/24 & 1.19 & 24/24 & 1.47 \\
    \bottomrule
  \end{tabular}
\end{table}

The portfolio-level ablation is consistent with this conclusion: in the most favourable case, blends based on the monthly-input network outperform both the best linear specification and the best momentum portfolio in 18 of 24 value-weighted and 12 of 24 equal-weighted categories, compared with 24 and 24 for blends based on \MRCR{} (Table~\ref{tab:ablation}). Variants that did not improve upon \MRCR{} are reported in Appendix~\ref{app:variants}.

\subsection{Economic value: combining APS-Linear and \MRCR{}}\label{sec:blends}

\begin{figure}[tbp]
  \centering
  \includegraphics[width=\textwidth]{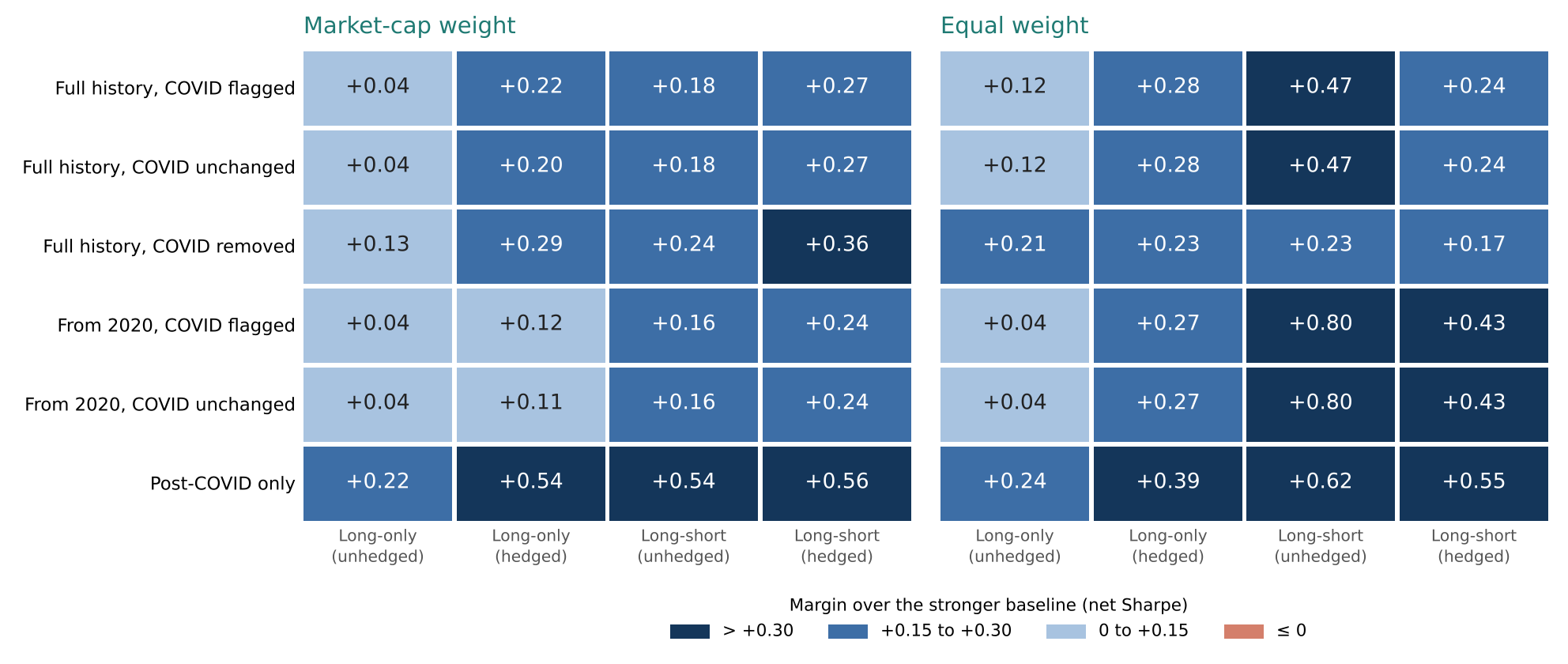}
  \caption{Net Sharpe-ratio margin of the best observed APS-Linear + \MRCR{} blend over the stronger of the best linear specification and the best momentum portfolio, by window (rows) and portfolio type (columns). Exploratory: the best of many blends per category; the five best blends per category are reported in Appendix~\ref{app:blends}.}
  \label{fig:blend-margin}
\end{figure}

Each blend is a fixed average of within-month ranks of a linear specification and \MRCR{} (90/10, 75/25 or 50/50, or one of several three- and four-way combinations including momentum), with no weights estimated \citep{bates1969combination,rapach2010out}. The best blend observed in each category outperforms both the best linear specification and the best momentum portfolio in 24 of 24 categories under both weighting schemes (Figure~\ref{fig:blend-margin}); under equal weighting, 22 of the 24 best blends include a one-quarter allocation to momentum, and without momentum the count falls to 16 of 24. The result does not depend on a single combination: at least five blends outperform both benchmarks in every category, and the five best blends of each category are listed in Appendix~\ref{app:blends}.

One possible explanation for the improvement from combining the two signals is the economic principle of forecast combination. The effectiveness of combining forecasts depends not only on their individual predictive accuracy, but also on the covariance of their forecast errors. Where models capture different components of the return-generating process, combining their forecasts can potentially reduce the influence of model-specific estimation errors and improve the aggregate prediction. When two models capture different components of the return-generating process, their combination can reduce the influence of model-specific estimation errors and produce a more robust aggregate signal. In portfolio terms, this is analogous to the role of covariance in mean-variance optimisation: the contribution of an asset or signal depends not only on its standalone characteristics, but also on how it behaves relative to the existing portfolio. The consistent improvement over APS-Linear therefore suggests that \MRCR{} contributes information that is useful in combination with an established linear signal. Its economic value may consequently arise from the diversification of predictive information rather than from standalone superiority across every portfolio category.

As with the selection of the best specification in each category, these portfolio results are descriptive; the stock-level regressions above constitute the inferential evidence.

\section{Discussion}\label{sec:discussion}

\paragraph{What the network learns.} The stock-level results indicate that the daily trading history of a stock contains information about its next-month return that is captured neither by twelve monthly observations of its price path, nor by a non-linear model of those observations, nor by momentum. This information concerns the manner in which price movements unfold---their confirmation by volume, their persistence, and their reversal---which convolutional filters and recurrent state are designed to represent and which a linear model of monthly features cannot.

\paragraph{Implications for portfolio construction.} The multi-resolution signal complements rather than replaces the linear signal. Its portfolio value arises from combination with APS-Linear, consistent with the spanning and forecast-combination literatures \citep{huberman1987mean,barillas2017which,rapach2010out}. Its magnitude depends on the weighting scheme in a manner explained by firm size, in line with evidence that portfolio construction conditions which signals appear valuable \citep{malladi2017equal,taljaard2021equal}; the signal nevertheless persists among the largest firms.

This distinction is closely related to mean-variance spanning \citep{huberman1987mean}. An additional investment signal is valuable when it improves the risk-return opportunities available to an existing portfolio, rather than simply generating superior standalone returns. The positive spanning alphas and improvements in fixed-weight combinations provide suggestive evidence that \MRCR{} contributes to the investment opportunity set of an APS-Linear-based strategy, although the statistical significance of individual portfolio-level spanning tests remains limited. This reinforces the importance of evaluating predictive models according to their marginal contribution to portfolio performance, rather than relying exclusively on standalone Sharpe ratios.

\paragraph{Economic interpretation.} A predictable component in short-horizon trading patterns is consistent with gradual information diffusion and limited attention \citep{hong1999unified,dellavigna2009investor}, and with momentum being a coarse summary of a richer price path. As with any predictive evidence, the results characterise what the price history forecasts rather than why; risk-based interpretations can be examined further with a broader set of factor controls.

This distinction is important because two securities can exhibit identical cumulative returns while following substantially different price paths. One may experience a gradual and persistent appreciation, while another may reach the same cumulative return through a small number of sharp price movements or a subsequent reversal. These differences may contain information about the persistence and stability of return-generating processes that is lost when price history is compressed into a single cumulative return measure. From a cross-sectional perspective, the ability to distinguish between these paths could improve the ordering of securities by their subsequent return potential. In this sense, \MRCR{} may capture information contained in the temporal structure of returns rather than simply identifying securities that have performed well in the past.

\section{Limitations and future work}\label{sec:limitations}

The analysis covers the current constituents of the S\&P 500 over a single test period (2017--2026); extending it to point-in-time index membership and to a locked out-of-sample replication on 2027 data are natural next steps. The contribution of the uncertainty term in the gate \eqref{eq:gate} will be isolated by an ablation with a conventional learned gate, and factor-model controls beyond momentum, reversal, size and market exposure will further sharpen the economic interpretation. Additional robustness information is reported in Appendix~\ref{app:robustness}.

\section{Conclusion}\label{sec:conclusion}

A multi-resolution convolutional--recurrent network that processes the last 60 trading days of each stock extracts cross-sectional return information not contained in the best linear model of the monthly price path, momentum, short-term reversal or size. This information persists under both equal and value weighting, is present among the largest firms, and is reproduced neither by a non-linear model of the monthly features nor by the same architecture trained on monthly inputs. In portfolios it is most valuable as a complement to the linear signal, improving Sharpe ratios consistently and, under equal weighting, significantly. The results suggest that temporal resolution, rather than model capacity alone, is what allows non-linear models to add to linear ones in large-capitalisation equities.


\ifblind\else
\section*{Acknowledgements}
\addcontentsline{toc}{section}{Acknowledgements}
The authors gratefully acknowledge Jothsna Sri Kathyayani Chillimuntha for her contributions to the implementation of beta-hedging code and for her valuable assistance in reviewing the models, experimental methodology, and results.

\section*{AI Acknowledgement}
\addcontentsline{toc}{section}{Acknowledgements}
The authors have used AI tools to plan the manuscript structure, polish author-written text, create figures and diagrams, and generate parts of the code.  AI has not been used for ideation, research design, or the architectural design of APS-MRCR, which are the authors’ own work. The authors have reviewed all AI-assisted output and take full responsibility for the manuscript.

\section*{Data and code availability}
\addcontentsline{toc}{section}{Data and code availability}
The data and code supporting the findings of this study are available from the corresponding author upon reasonable request.

\fi

{\singlespacing
\printbibliography[heading=bibintoc,title={References}]}

@article{asness2013value,
  author       = {Asness, Clifford S. and Moskowitz, Tobias J. and Pedersen, Lasse Heje},
  title        = {Value and Momentum Everywhere},
  journaltitle = {Journal of Finance},
  date         = {2013},
  volume       = {68},
  number       = {3},
  pages        = {929--985}
}

@article{avramov2023machine,
  author       = {Avramov, Doron and Cheng, Si and Metzker, Lior},
  title        = {Machine Learning vs. Economic Restrictions: Evidence from Stock Return Predictability},
  journaltitle = {Management Science},
  date         = {2023},
  volume       = {69},
  number       = {5},
  pages        = {2587--2619}
}

@online{bai2018empirical,
  author       = {Bai, Shaojie and Kolter, J. Zico and Koltun, Vladlen},
  title        = {An Empirical Evaluation of Generic Convolutional and Recurrent Networks for Sequence Modeling},
  date         = {2018},
  eprinttype   = {arxiv},
  eprint       = {1803.01271},
  pubstate     = {preprint}
}

@article{baltrusaitis2019multimodal,
  author       = {Baltru{\v s}aitis, Tadas and Ahuja, Chaitanya and Morency, Louis-Philippe},
  title        = {Multimodal Machine Learning: A Survey and Taxonomy},
  journaltitle = {{IEEE} Transactions on Pattern Analysis and Machine Intelligence},
  date         = {2019},
  volume       = {41},
  number       = {2},
  pages        = {423--443},
  doi          = {10.1109/TPAMI.2018.2798607}
}

@article{barillas2017which,
  author       = {Barillas, Francisco and Shanken, Jay},
  title        = {Which Alpha?},
  journaltitle = {Review of Financial Studies},
  date         = {2017},
  volume       = {30},
  number       = {4},
  pages        = {1316--1338}
}

@article{bates1969combination,
  author       = {Bates, J. M. and Granger, C. W. J.},
  title        = {The Combination of Forecasts},
  journaltitle = {Operational Research Quarterly},
  date         = {1969},
  volume       = {20},
  number       = {4},
  pages        = {451--468}
}

@article{brock1992simple,
  author       = {Brock, William and Lakonishok, Josef and LeBaron, Blake},
  title        = {Simple Technical Trading Rules and the Stochastic Properties of Stock Returns},
  journaltitle = {Journal of Finance},
  date         = {1992},
  volume       = {47},
  number       = {5},
  pages        = {1731--1764}
}

@article{carhart1997persistence,
  author       = {Carhart, Mark M.},
  title        = {On Persistence in Mutual Fund Performance},
  journaltitle = {Journal of Finance},
  date         = {1997},
  volume       = {52},
  number       = {1},
  pages        = {57--82}
}

@article{chen2024deep,
  author       = {Chen, Luyang and Pelger, Markus and Zhu, Jason},
  title        = {Deep Learning in Asset Pricing},
  journaltitle = {Management Science},
  date         = {2024},
  volume       = {70},
  number       = {2},
  pages        = {714--750},
  doi          = {10.1287/mnsc.2023.4695}
}

@inproceedings{cho2014learning,
  author       = {Cho, Kyunghyun and van Merri{\"e}nboer, Bart and Gulcehre, Caglar and Bahdanau, Dzmitry and Bougares, Fethi and Schwenk, Holger and Bengio, Yoshua},
  title        = {Learning Phrase Representations Using {RNN} Encoder--Decoder for Statistical Machine Translation},
  booktitle    = {Proceedings of the 2014 Conference on Empirical Methods in Natural Language Processing ({EMNLP})},
  date         = {2014},
  pages        = {1724--1734},
  doi          = {10.3115/v1/D14-1179}
}

@article{daniel2016momentum,
  author       = {Daniel, Kent and Moskowitz, Tobias J.},
  title        = {Momentum Crashes},
  journaltitle = {Journal of Financial Economics},
  date         = {2016},
  volume       = {122},
  number       = {2},
  pages        = {221--247}
}

@article{dellavigna2009investor,
  author       = {DellaVigna, Stefano and Pollet, Joshua M.},
  title        = {Investor Inattention and {Friday} Earnings Announcements},
  journaltitle = {Journal of Finance},
  date         = {2009},
  volume       = {64},
  number       = {2},
  pages        = {709--749},
  doi          = {10.1111/j.1540-6261.2009.01447.x}
}

@article{fama1973risk,
  author       = {Fama, Eugene F. and MacBeth, James D.},
  title        = {Risk, Return, and Equilibrium: Empirical Tests},
  journaltitle = {Journal of Political Economy},
  date         = {1973},
  volume       = {81},
  number       = {3},
  pages        = {607--636}
}

@article{feng2019temporal,
  author       = {Feng, Fuli and He, Xiangnan and Wang, Xiang and Luo, Cheng and Liu, Yiqun and Chua, Tat-Seng},
  title        = {Temporal Relational Ranking for Stock Prediction},
  journaltitle = {{ACM} Transactions on Information Systems},
  date         = {2019},
  volume       = {37},
  number       = {2},
  pages        = {1--30},
  doi          = {10.1145/3309547}
}

@article{fischer2018deep,
  author       = {Fischer, Thomas and Krauss, Christopher},
  title        = {Deep Learning with Long Short-Term Memory Networks for Financial Market Predictions},
  journaltitle = {European Journal of Operational Research},
  date         = {2018},
  volume       = {270},
  number       = {2},
  pages        = {654--669},
  doi          = {10.1016/j.ejor.2017.11.054}
}

@article{ghysels2006predicting,
  author       = {Ghysels, Eric and Santa-Clara, Pedro and Valkanov, Rossen},
  title        = {Predicting Volatility: Getting the Most Out of Return Data Sampled at Different Frequencies},
  journaltitle = {Journal of Econometrics},
  date         = {2006},
  volume       = {131},
  number       = {1--2},
  pages        = {59--95},
  doi          = {10.1016/j.jeconom.2005.01.004}
}

@article{gu2020empirical,
  author       = {Gu, Shihao and Kelly, Bryan and Xiu, Dacheng},
  title        = {Empirical Asset Pricing via Machine Learning},
  journaltitle = {Review of Financial Studies},
  date         = {2020},
  volume       = {33},
  number       = {5},
  pages        = {2223--2273}
}

@article{harvey2016and,
  author       = {Harvey, Campbell R. and Liu, Yan and Zhu, Heqing},
  title        = {\ldots{} and the Cross-Section of Expected Returns},
  journaltitle = {Review of Financial Studies},
  date         = {2016},
  volume       = {29},
  number       = {1},
  pages        = {5--68}
}

@article{hong1999unified,
  author       = {Hong, Harrison and Stein, Jeremy C.},
  title        = {A Unified Theory of Underreaction, Momentum Trading, and Overreaction in Asset Markets},
  journaltitle = {Journal of Finance},
  date         = {1999},
  volume       = {54},
  number       = {6},
  pages        = {2143--2184},
  doi          = {10.1111/0022-1082.00184}
}

@article{hou2020replicating,
  author       = {Hou, Kewei and Xue, Chen and Zhang, Lu},
  title        = {Replicating Anomalies},
  journaltitle = {Review of Financial Studies},
  date         = {2020},
  volume       = {33},
  number       = {5},
  pages        = {2019--2133}
}

@article{huberman1987mean,
  author       = {Huberman, Gur and Kandel, Shmuel},
  title        = {Mean-Variance Spanning},
  journaltitle = {Journal of Finance},
  date         = {1987},
  volume       = {42},
  number       = {4},
  pages        = {873--888}
}

@article{jacobs1991adaptive,
  author       = {Jacobs, Robert A. and Jordan, Michael I. and Nowlan, Steven J. and Hinton, Geoffrey E.},
  title        = {Adaptive Mixtures of Local Experts},
  journaltitle = {Neural Computation},
  date         = {1991},
  volume       = {3},
  number       = {1},
  pages        = {79--87},
  doi          = {10.1162/neco.1991.3.1.79}
}

@article{jegadeesh1993returns,
  author       = {Jegadeesh, Narasimhan and Titman, Sheridan},
  title        = {Returns to Buying Winners and Selling Losers: Implications for Stock Market Efficiency},
  journaltitle = {Journal of Finance},
  date         = {1993},
  volume       = {48},
  number       = {1},
  pages        = {65--91}
}

@article{jiang2023reimagining,
  author       = {Jiang, Jingwen and Kelly, Bryan and Xiu, Dacheng},
  title        = {(Re-){Imag}(in)ing Price Trends},
  journaltitle = {Journal of Finance},
  date         = {2023},
  volume       = {78},
  number       = {6},
  pages        = {3193--3249}
}

@article{jobson1981performance,
  author       = {Jobson, J. D. and Korkie, Bob M.},
  title        = {Performance Hypothesis Testing with the {Sharpe} and {Treynor} Measures},
  journaltitle = {Journal of Finance},
  date         = {1981},
  volume       = {36},
  number       = {4},
  pages        = {889--908}
}

@article{kelly2024virtue,
  author       = {Kelly, Bryan and Malamud, Semyon and Zhou, Kangying},
  title        = {The Virtue of Complexity in Return Prediction},
  journaltitle = {Journal of Finance},
  date         = {2024},
  volume       = {79},
  number       = {1},
  pages        = {459--503},
  doi          = {10.1111/jofi.13298}
}

@inproceedings{kendall2017uncertainties,
  author       = {Kendall, Alex and Gal, Yarin},
  title        = {What Uncertainties Do We Need in {Bayesian} Deep Learning for Computer Vision?},
  booktitle    = {Advances in Neural Information Processing Systems 30 ({NeurIPS} 2017)},
  date         = {2017}
}

@inproceedings{lakshminarayanan2017simple,
  author       = {Lakshminarayanan, Balaji and Pritzel, Alexander and Blundell, Charles},
  title        = {Simple and Scalable Predictive Uncertainty Estimation Using Deep Ensembles},
  booktitle    = {Advances in Neural Information Processing Systems 30 ({NeurIPS} 2017)},
  date         = {2017}
}

@article{lalwani2026empirical,
  author       = {Lalwani, Vaibhav and Meshram, Vedprakash and Jindal, Varun},
  title        = {Empirical Asset Pricing via Machine Learning: The Role of Research Design Choices},
  journaltitle = {European Financial Management},
  date         = {2026},
  volume       = {32},
  pages        = {816--833},
  doi          = {10.1111/eufm.70033}
}

@article{lecun1998gradient,
  author       = {LeCun, Yann and Bottou, L{\'e}on and Bengio, Yoshua and Haffner, Patrick},
  title        = {Gradient-Based Learning Applied to Document Recognition},
  journaltitle = {Proceedings of the {IEEE}},
  date         = {1998},
  volume       = {86},
  number       = {11},
  pages        = {2278--2324},
  doi          = {10.1109/5.726791}
}

@article{lim2021temporal,
  author       = {Lim, Bryan and Ar{\i}k, Sercan {\"O}. and Loeff, Nicolas and Pfister, Tomas},
  title        = {Temporal Fusion Transformers for Interpretable Multi-Horizon Time Series Forecasting},
  journaltitle = {International Journal of Forecasting},
  date         = {2021},
  volume       = {37},
  number       = {4},
  pages        = {1748--1764},
  doi          = {10.1016/j.ijforecast.2021.03.012}
}

@article{livieris2020cnn,
  author       = {Livieris, Ioannis E. and Pintelas, Emmanuel and Pintelas, Panagiotis},
  title        = {A {CNN--LSTM} Model for Gold Price Time-Series Forecasting},
  journaltitle = {Neural Computing and Applications},
  date         = {2020},
  volume       = {32},
  pages        = {17351--17360},
  doi          = {10.1007/s00521-020-04867-x}
}

@article{lo2000foundations,
  author       = {Lo, Andrew W. and Mamaysky, Harry and Wang, Jiang},
  title        = {Foundations of Technical Analysis: Computational Algorithms, Statistical Inference, and Empirical Implementation},
  journaltitle = {Journal of Finance},
  date         = {2000},
  volume       = {55},
  number       = {4},
  pages        = {1705--1765}
}

@article{malladi2017equal,
  author       = {Malladi, Rama and Fabozzi, Frank J.},
  title        = {Equal-Weighted Strategy: Why It Outperforms Value-Weighted Strategies? Theory and Evidence},
  journaltitle = {Journal of Asset Management},
  date         = {2017},
  volume       = {18},
  number       = {3},
  pages        = {188--208},
  doi          = {10.1057/s41260-016-0033-4}
}

@article{memmel2003performance,
  author       = {Memmel, Christoph},
  title        = {Performance Hypothesis Testing with the {Sharpe} Ratio},
  journaltitle = {Finance Letters},
  date         = {2003},
  volume       = {1},
  pages        = {21--23}
}

@article{murray2024charting,
  author       = {Murray, Scott and Xia, Yusen and Xiao, Houping},
  title        = {Charting by Machines},
  journaltitle = {Journal of Financial Economics},
  date         = {2024},
  volume       = {153},
  pages        = {103791}
}

@article{newey1987simple,
  author       = {Newey, Whitney K. and West, Kenneth D.},
  title        = {A Simple, Positive Semi-Definite, Heteroskedasticity and Autocorrelation Consistent Covariance Matrix},
  journaltitle = {Econometrica},
  date         = {1987},
  volume       = {55},
  number       = {3},
  pages        = {703--708}
}

@inproceedings{nix1994estimating,
  author       = {Nix, David A. and Weigend, Andreas S.},
  title        = {Estimating the Mean and Variance of the Target Probability Distribution},
  booktitle    = {Proceedings of 1994 {IEEE} International Conference on Neural Networks},
  date         = {1994},
  volume       = {1},
  pages        = {55--60},
  doi          = {10.1109/ICNN.1994.374138}
}

@article{rapach2010out,
  author       = {Rapach, David E. and Strauss, Jack K. and Zhou, Guofu},
  title        = {Out-of-Sample Equity Premium Prediction: Combination Forecasts and Links to the Real Economy},
  journaltitle = {Review of Financial Studies},
  date         = {2010},
  volume       = {23},
  number       = {2},
  pages        = {821--862}
}

@inproceedings{seitzer2022pitfalls,
  author       = {Seitzer, Maximilian and Tavakoli, Arash and Antic, Dimitrije and Martius, Georg},
  title        = {On the Pitfalls of Heteroscedastic Uncertainty Estimation with Probabilistic Neural Networks},
  booktitle    = {International Conference on Learning Representations ({ICLR})},
  date         = {2022}
}

@article{sezer2020financial,
  author       = {Sezer, Omer Berat and Gudelek, Mehmet Ugur and Ozbayoglu, Ahmet Murat},
  title        = {Financial Time Series Forecasting with Deep Learning: A Systematic Literature Review: 2005--2019},
  journaltitle = {Applied Soft Computing},
  date         = {2020},
  volume       = {90},
  pages        = {106181},
  doi          = {10.1016/j.asoc.2020.106181}
}

@article{sirignano2019universal,
  author       = {Sirignano, Justin and Cont, Rama},
  title        = {Universal Features of Price Formation in Financial Markets: Perspectives from Deep Learning},
  journaltitle = {Quantitative Finance},
  date         = {2019},
  volume       = {19},
  number       = {9},
  pages        = {1449--1459},
  doi          = {10.1080/14697688.2019.1622295}
}

@article{taljaard2021equal,
  author       = {Taljaard, Byran and Mar{\'e}, Eben},
  title        = {Why Has the Equal Weight Portfolio Underperformed and What Can We Do about It?},
  journaltitle = {Quantitative Finance},
  date         = {2021},
  volume       = {21},
  number       = {11},
  pages        = {1855--1868},
  doi          = {10.1080/14697688.2021.1889020}
}

@article{wang2026fusionlstm,
  author       = {Wang, T. W. and Shaikh, Z. A. and Yong, S. L. and Elmannai, H. and Por, L. Y.},
  title        = {{FusionLSTM-CNF}: A Confidence-Calibrated Multi-Modal Late Fusion Framework for Robust Stock Movement Prediction Under Uncertainty},
  journaltitle = {Scientific Reports},
  date         = {2026},
  volume       = {16},
  pages        = {17494},
  doi          = {10.1038/s41598-026-43381-3}
}

@article{white2000reality,
  author       = {White, Halbert},
  title        = {A Reality Check for Data Snooping},
  journaltitle = {Econometrica},
  date         = {2000},
  volume       = {68},
  number       = {5},
  pages        = {1097--1126}
}

@article{zhang2019deeplob,
  author       = {Zhang, Zihao and Zohren, Stefan and Roberts, Stephen},
  title        = {{DeepLOB}: Deep Convolutional Neural Networks for Limit Order Books},
  journaltitle = {{IEEE} Transactions on Signal Processing},
  date         = {2019},
  volume       = {67},
  number       = {11},
  pages        = {3001--3012},
  doi          = {10.1109/TSP.2019.2907260}
}

\clearpage
\appendix

\section{Hyperparameters}\label{app:hyperparameters}

\begin{table}[H]
  \centering
  \small
  \caption{\MRCR{} hyperparameters}
  \label{tab:hyperparameters}
  \begin{tabularx}{\textwidth}{@{}lX@{}}
    \toprule
    Sequence length / steps after pooling           & 60 days / 15 steps \\
    Convolution filters (stock, market)             & $2\times32$, $2\times16$; kernels 3 and 5; second layer kernel 3 \\
    GRU units / monthly network                     & 64 / 128--64 \\
    Dropout                                         & 0.2 (encoders, heads), 0.1 and 0.3 (monthly network) \\
    Optimiser                                       & AdamW, lr $10^{-3}$, weight decay $10^{-4}$, gradient clip 1 \\
    Batch / steps per epoch / max epochs / patience & 512 / 80 / 12 / 3 \\
    Validation                                      & last 12 months before each yearly refit; criterion: rank IC \\
    Ensemble                                        & 3 seeds \\
    Gate                                            & $\gamma = \softplus(\cdot)$, initialised at 1; per-branch gate MLP with 16 tanh units \\
    \bottomrule
  \end{tabularx}
\end{table}

\section{The 69 APS features and the monthly specifications}\label{app:features}

Every input for forecast month $t$ uses only data available at the end of month $t-1$. The 69 features fall into eight families.

\begin{itemize}
  \item \textbf{Cumulative returns (12):} $\mathit{CR}_{k}$, the cumulative return over the first $k$ months of the trailing twelve, $k = 1, \ldots, 12$ \citep{murray2024charting}; $\mathit{CR}_{12}$ is the twelve-month return.
  \item \textbf{Path (8):} the twelve-month return skipping the most recent month, the most recent month's return, the twelve-month cumulative return, and the slope, volatility, smoothness, efficiency (net move over distance travelled) and curvature of the twelve-month path.
  \item \textbf{Momentum (8):} returns over one, three, six and twelve months, the acceleration of the three-month relative to the twelve-month return, and the distance of the price from its three-, six- and twelve-month moving averages.
  \item \textbf{Volatility (8):} volatility over three, six and twelve months, trading range, maximum drawdown over six and twelve months, average true range, and Bollinger-band width.
  \item \textbf{Volume (6):} changes in volume over one and three months, volume and dollar-volume $z$-scores, on-balance volume, and its three-month change.
  \item \textbf{Trend (8):} moving averages at three, six and twelve months, their slopes, and trend consistency over six and twelve months.
  \item \textbf{Signal (10):} RSI, the MACD line, signal and histogram, Bollinger position and breakout signal, three moving-average crossover signals, and an on-balance-volume signal, used as inputs rather than trading rules \citep{brock1992simple,lo2000foundations}.
  \item \textbf{Shape (9):} smoothness and curvature over six and twelve months, the share of up months over six and twelve months, skewness and kurtosis of past returns, and the twelve-month price-path efficiency.
\end{itemize}

Features with absolute correlation of at least 0.90 are clustered within eight economic families and one representative per cluster is kept, chosen on data before 2017; with the full set and the return path alone this gives four feature sets. APS-Linear (OLS, ridge) and APS-Tree (random forest, XGBoost) are fitted on each feature set under four estimation schemes (fixed on data to 2016, fixed to 2019, fixed to 2019 and re-estimated from 2023, and walk-forward re-estimation every 6 or 12 months) and three COVID treatments, giving 48 specifications in each of the three full-history windows and 64 in each of the three later windows.

\section{Variants that did not improve upon \MRCR{}}\label{app:variants}

\begin{table}[H]
  \centering
  \small
  \caption{Variants that did not improve upon \MRCR{}}
  \label{tab:variants}
  \begin{tabularx}{\textwidth}{@{}lX@{}}
    \toprule
    Variant & Outcome \\
    \midrule
    CNN--GRU on daily prices only                     & IC 0.010 \\
    \MRCR{}-Ridge: \MRCR{} + a gated ridge backbone   & IC 0.025, below \MRCR{}'s 0.032; the ridge branch received about 3\% of the gate weight \\
    \MRCR{} (monthly) alone                           & beats the best APS-Linear/APS-Tree specification in 2 of 24 value-weighted categories \\
    Ridge + neural residual                           & negative \\
    Neural mixture of experts over all models         & 0 of 24 value-weighted categories beat both baselines \\
    ``Best where least confident'' hypothesis         & failed its pre-registered test \\
    \bottomrule
  \end{tabularx}
\end{table}

\section{Additional results and robustness}\label{app:robustness}

\begin{table}[H]
  \centering
  \small
  \caption{Full portfolio statistics across the 24 categories of each weighting scheme (complements Table~\ref{tab:portfolio})}
  \label{tab:portfolio-full}
  \begin{tabular}{@{}lcc@{}}
    \toprule
    & Value weight & Equal weight \\
    \midrule
    \multicolumn{3}{@{}l}{\textit{One fixed \MRCR{} (no selection)}} \\
    Alpha over best momentum book $> 0$                        & 24/24 & 24/24 \\
    \quad significant at 5\%                                   & 7/24  & 7/24 \\
    Alpha over best linear + best momentum + market $> 0$      & 21/24 & 23/24 \\
    \quad significant at 5\%                                   & 0/24  & 0/24 \\
    50/50 with best linear book raises its net Sharpe          & 17/24 & 18/24 \\
    50/50 with best momentum book raises its net Sharpe        & 24/24 & 20/24 \\
    Higher net Sharpe than the best of $\approx$30 linear models & 7/24 & 10/24 \\
    \addlinespace
    \multicolumn{3}{@{}l}{\textit{Best observed APS-Linear + \MRCR{} blend per category (exploratory)}} \\
    Higher net Sharpe than best linear and best momentum       & 24/24 & 24/24 \\
    Beats its own linear partner (net Sharpe)                  & 24/24 & 24/24 \\
    \quad significant at 5\% (Jobson--Korkie--Memmel)          & 2/24  & 23/24 \\
    Alpha over best momentum significant at 5\%                & 20/24 & 24/24 \\
    Alpha over best linear + best momentum significant at 5\%  & 11/24 & 13/24 \\
    Mean net Sharpe: blend / best linear / best momentum       & 1.28 / 1.05 / 0.73 & 1.47 / 1.02 / 0.93 \\
    Mean alpha of \MRCR{} over best linear + momentum (\%/yr)  & 3.7 & 3.9 \\
    \bottomrule
  \end{tabular}
  \tabnote{Alphas on gross returns with Newey--West $t$-statistics; Sharpe ratios net of 10 basis points; Sharpe differences tested with the Jobson--Korkie test with Memmel's correction.}
\end{table}

\paragraph{Power of category-level portfolio tests.} The spanning alpha of a single \MRCR{} relative to the best linear and best momentum portfolios is positive in 44 of 48 categories but, taken category by category, does not reach significance: two highly correlated long--short portfolios over 42--114 months provide limited power, which is why the stock-level regressions are the primary test. As a standalone portfolio, a single pre-specified \MRCR{} achieves a higher net Sharpe ratio than the best of approximately 30 linear specifications (each selected on the test period) in 7 of 24 value-weighted and 10 of 24 equal-weighted categories; its value lies in combination with the linear signal.

\paragraph{Monthly-input network.} The paired monthly IC difference between \MRCR{} and \MRCR{} (monthly) is 0.0084 ($t = 0.80$); the two models nevertheless carry distinct information, as the regressions of Section~\ref{sec:h3} show.

\paragraph{Turnover and training variance.} \MRCR{} has a monthly turnover of 285\% in the value-weighted long--short portfolio, against 232\% for APS-Linear; results are net of 10 basis points per side. Results are based on one three-seed ensemble with a training budget below the pre-registered one; neural-network results vary across training runs, and a ten-seed replication is planned.

\section{Top blends per category}\label{app:blends}

\begin{figure}[H]
  \centering
  \includegraphics[width=\textwidth]{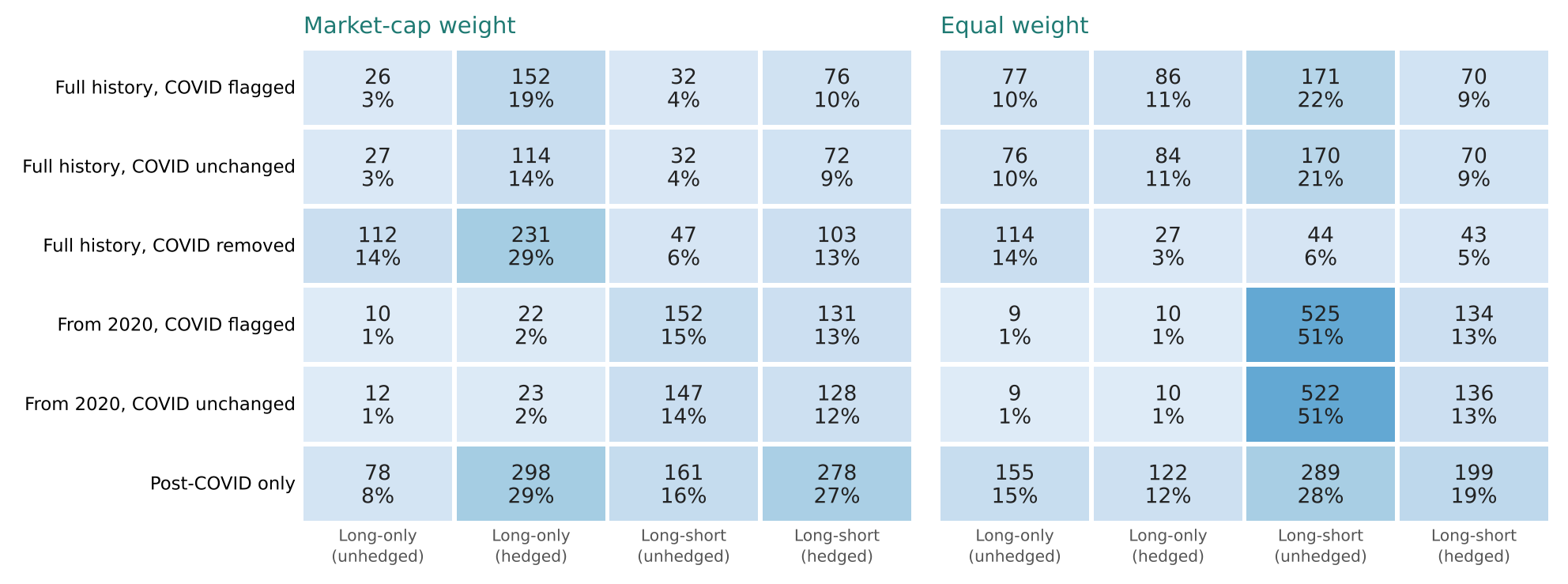}
  \caption{Number and share of blends per category that beat both the best linear model and the best momentum book.}
  \label{fig:blend-counts}
\end{figure}

\ifblind
The five blends with the highest net Sharpe ratio in each of the 48 categories, together with their linear components, are provided in the replication files, which are withheld during review to preserve anonymity.
\else
The five blends with the highest net Sharpe ratio in each of the 48 categories, together with their linear components, are provided in the replication files (\path{outputs/aps_daily/v6/search_cells_*.csv.gz}).
\fi
Figure~\ref{fig:blend-counts} shows how many blends in each category beat both baselines.

\section{Reproducibility}\label{app:reproducibility}

\ifblind
All code, configuration files and table-generating scripts will be released with the published version. They are withheld during review because the repository identifies the authors.
\else
\begin{sloppypar}\noindent
Code: \path{tensorstreet_ai_indicator/experiments/aps_daily/} (\path{nets.py}, \path{train.py}, \path{v6_incremental.py}, \path{v6_hypotheses.py}); tables: \path{papers/aps/make_tables.py}. Internal names: \MRCR{} = \path{E6_fusion_conf}; \MRCR{} (monthly) = APS-FusionNet (\path{apsnet.py}); APS-Linear and APS-Tree = the 48--64 monthly specifications per window in \path{experiments/registry.py}.
\end{sloppypar}
\fi

\end{document}